\documentclass{fairmeta}

\usepackage{amsmath}
\usepackage{amssymb}

\usepackage{comment}
\usepackage{multirow}
\usepackage{placeins}
\usepackage{tikz}
\usetikzlibrary{spy,backgrounds}
\usepackage[permil]{overpic}

\usepackage{array}
\usepackage{soul}
\newcolumntype{M}[1]{>{\centering\arraybackslash}m{#1}}
\newlength\tmpcolwidth

\newcommand{\depth}{\boldsymbol{t}}
\newcommand{\colour}{\boldsymbol{c}}
\newcommand{\field}{\mathcal{F}}
\DeclareMathOperator{\relu}{ReLU}

\definecolor{lightblue}{HTML}{0080FE}
\definecolor{darkblue}{HTML}{000080}

\newcommand{\editremove}[1]{}

\newcommand{\editremoveblock}[1]{}
\newcommand{\editnote}[1]{}

\newcommand{\editremoveplain}[1]{}

\hypersetup{pdftitle={Hybrid Mesh and Gaussian Representations for Efficient Rendering of Radiance Fields}}

\title{Hybrid Mesh and Gaussian Representations for Efficient Rendering of Radiance Fields}

\author[1,*]{Victor Rong}
\author[2]{Nicholas Milef}
\author[2]{Yang Zhou}
\author[2]{Frank Yang}
\author[2]{Sanchit Garg}
\author[2]{Dario Seyb}
\author[2]{Todd Keeler}
\author[2]{Carl Marshall}

\affiliation[1]{University of Toronto}
\affiliation[2]{Meta}

\contribution[*]{Work done while interning at Meta}

\abstract{
    Gaussian splatting is able to reconstruct 3D scenes by compositing hundreds of overlapping splats per pixel, providing gradient signal during optimization and enabling high visual fidelity but incurring high overdraw. In contrast, artist-created 3D scenes primarily use textured meshes to model opaque surfaces, which can be rasterized efficiently with depth-testing. However, the discontinuous nature of mesh rasterization makes it challenging for meshes to be iteratively optimized for novel view synthesis and they struggle to model volumetric effects and thin geometries. We propose a hybrid representation that models as much of the scene as possible using a textured mesh while augmenting it with Gaussian splats. Central to our approach is a joint optimization scheme which encourages the mesh to capture the scene's opaque regions while the splats model the rest. To enable this, we introduce a hybrid rendering equation that supports differentiable occlusions between Gaussians and meshes. Our hybrid models achieve as much as 0.1 better LPIPS while rendering as efficiently as existing methods for Gaussian splatting models on consumer hardware.
}

\date{\today}
\correspondence{Victor Rong at \email{vrong@cs.toronto.edu}}

\begin{document}

\maketitle

\begin{figure}[h!]
  \includegraphics[width=\textwidth]{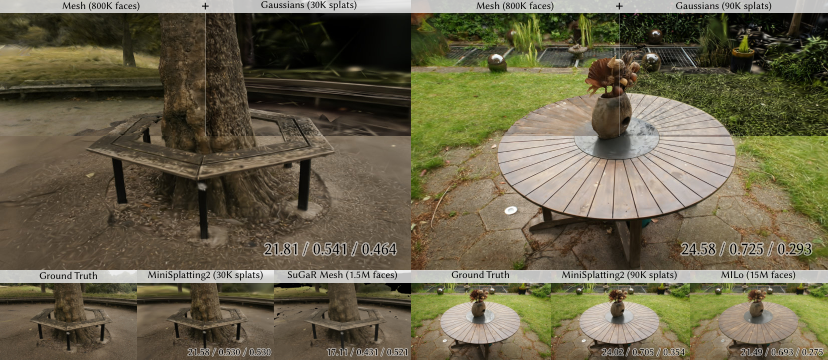}
  \caption{\textbf{Hybrid mesh and Gaussians.} Our hybrid mesh and Gaussians representation uses Gaussians sparsely and relies on fast mesh rasterization where possible.}
  \label{fig:teaser}
\end{figure}

\section{Introduction}

The task of novel view synthesis is to generate renders from new viewpoints given a set of posed images. This problem has been tackled for decades in computer graphics and vision, and a significant amount of progress has been made in recent years through differentiable rendering. In this framework, a 3D representation is optimized by rendering it from ground truth poses and backpropagating the gradient from the image loss to the representation parameters. The dominant representation is 3D Gaussian splatting (3DGS), thanks to its high quality and fast rasterization scheme. However, Gaussian splatting is still inefficient relative to traditional mesh-based rasterization.

This is due to \textit{primitive overlap} and the redundant \textit{overdraw} that ensues. Gaussian splatting achieves photorealistic renders by compositing a large number -- often millions -- of splats. These splats are rasterized by projecting 3D Gaussians onto camera-facing translucent quads. Due to their size and overlap, each quad ends up generating many fragments per pixel, i.e. a high overdraw. Our goal is to achieve efficient rendering by reducing this computational burden.

Our central insight is that Gaussian splatting is fundamentally volumetric and relies on redundant overlapping coverage, even though most scenes are largely composed of opaque surfaces for which \textit{more efficient representations exist}. Real-time rendering applications have historically relied on rasterizing triangle meshes due to native hardware acceleration~\citep{akenine2019real}. Opaque triangle meshes tend to have less overdraw because they describe surfaces that tessellate into disjoint elements, unlike Gaussian splats that overlap significantly and need to be blended. Additionally, opaque triangles are accelerated through hardware depth testing, removing the need to invoke the fragment shader and write to the framebuffer for occluded fragments. In mesh rendering, \textit{textures} are often mapped onto the surface to provide additional detail to the appearance and other properties~\citep{heckbert2007survey}, with GPU hardware having evolved to make texture mapping efficient. As a result, meshes are the default representation for graphics pipelines. These are typically created by expert artists through 3D modeling software.

However, automated mesh extraction for novel view synthesis is challenging. Meshes produced by existing image-based reconstruction methods can have tens of millions of faces~\citep{guedon2025milo,yu2024gaussian}. This is in part due to the difficulty of modifying mesh connectivity in a differentiable rendering scheme~\citep{nicolet2021large}. Furthermore, opaque meshes alone are not able to capture volumetric effects and recent work on image-based mesh extraction trail behind Gaussian splatting in photometric quality~\citep{guedon2025milo,held2025meshsplatting}.

We propose a hybrid representation comprised of both a textured mesh and a set of Gaussian splats. This allows us to reconstruct both opaque surfaces and volumetric regions in an efficient manner. However, naively combining a trained Gaussian representation with a mesh representation does not provide a useful model. The Gaussian splats should only be added in areas where they are necessary to add details.

We establish a joint optimization pipeline that encourages sparsity in the Gaussians. By optimizing the hybrid render, the mesh and Gaussians are able to learn which details they are better suited for. We also propose a rendering equation that supports soft occlusion between Gaussians and meshes in a differentiable manner, and enables depth testing of Gaussians. Furthermore, we texture the mesh using a neural field during training, which can then be baked into a traditional UV-mapped texture afterward.

In summary,
\begin{itemize}
    \item We introduce a hybrid rendering equation with differentiable soft occlusion between Gaussians and a mesh.
    \item We propose an optimization pipeline that learns a mesh and Gaussian model jointly.
    \item We use a neural field to parameterize texture and occlusion strength information so that a lightweight mesh can be learnt.
    \item We evaluate our method on consumer hardware and demonstrate that our hybrid models yield better perceptual quality than Gaussian splatting models at the same speeds. 
\end{itemize}

\section{Related Work}

\subsection{Neural Radiance Fields}
Neural fields are a function over a given region which is defined as the output of a neural network. Seminal work from Mildenhall et al.~\citep{mildenhall2021nerf} use a multi-layer perceptron to implicitly model the radiance and density of a scene. This scene representation, known as a neural radiance field (NeRF), can be rendered from a camera pose by querying samples along each ray and aggregating them following the volumetric rendering equation. The parameters of the neural network can be optimized so that its renders from various poses fit the corresponding ground truth images. Though NeRFs achieved state-of-the-art rendering quality at the time, the rendering was slow as it required hundreds of computationally expensive neural network queries for each pixel. This prompted a large body of follow-up works to improve the rendering speed of NeRFs. One branch of these works reduced the number of samples required through proposal networks~\citep{barron2021mip,barron2022mip}, empty-space skipping~\citep{li2023nerfacc,lombardi2021mixture,wang2023adaptive}, and other acceleration strategies~\citep{reiser2021kilonerf}. A separate direction investigated more efficient neural architectures, primarily by moving the neural network's representational power into explicit spatial features. These feature structures include voxel grids~\citep{fridovich2022plenoxels,sun2022direct}, multiresolution hash-grids~\citep{muller2022instant}, hierarchical grids~\citep{martel2021acorn}, low-rank grids~\citep{chen2022tensorf,cao2023hexplane,fridovich2023k}, and point clouds~\citep{chen2023neurbf,xu2022point,zhang2023papr,chen20243d}.

\subsection{Gaussian Splatting}
Gaussian splatting is a 3D representation designed for novel view synthesis that uses a set of primitives rather than a neural field to parameterize scene appearance~\citep{kerbl20233d}.
Thanks to its explicit representation and lack of neural components, Gaussian splats can be efficiently rasterized. There have been many follow-up works, and we recommend the interested reader to the survey of \citet{bao20253d} for an overview. Relevant to this work are methods which improve the rendering efficiency and memory usage of Gaussian splatting. One key bottleneck for both is the number of Gaussian splats, which is dependent on the adaptive density control strategy used. The original 3DGS training uses heuristics based on primitives' positional gradients and opacities to inform where to add and remove splats. Later works reframe the density control as a stochastic process~\citep{kheradmand20243d}. In order to improve rendering speeds, better pruning and sparsification procedures have also been proposed~\citep{fang2024mini,zhang2025gaussianspa,hanson2025speedy}. A disjoint line of work has investigated different types of primitives with inspiration taken from textured meshes. TriangleSplatting~\citep{held2025triangle} proposes soft triangles as a primitive rather than volumetric 3D Gaussians. Textured splats have also been proposed in order to provide appearance details with fewer primitives~\citep{papantonakis2025content,rong2025gstex,rong2025nexels,chao2025textured,svitov2025billboard,zhang2025neural,wang2025neural}. Though incorporating textures leads to fewer primitives, texturing at a high overdraw leads to worse rendering speeds than plain Gaussian splatting, particularly if alpha textures are used~\citep{chao2025textured,svitov2025billboard}. Our representation instead only applies textures to opaque surfaces, ensuring that at most one texture look-up is done per pixel.

\subsection{Mesh Extraction}
Meshes are the most widely supported 3D representation, but learning a mesh from images is difficult. The initial works in differentiable rendering of meshes focused on optimizing meshes via their vertex positions and other attributes~\citep{li2018differentiable,liu2019soft,laine2020modular,hasselgren2021appearance,nicolet2021large}. However, the discrete connectivity of meshes poses a significant obstacle in learning the mesh directly. The connectivity cannot be modified in a standard gradient-based optimization pipeline so either the mesh must begin with an appropriate connectivity or there must be a method of altering the mesh's connectivity~\citep{fruhauf2024quadify}. One popular approach is to instead model the mesh, along with its connectivity, as the output of a differentiable mesh extraction routine. In particular, a line of works proposed learning meshes as the isosurface of a learnt neural field by establishing various differentiable isosurface extraction methods~\citep{liao2018deep,gao2020learning,shen2021deep,munkberg2022extracting,shen2023flexible,chen2022neural,yariv2023bakedsdf,reiser2024binary,tang2023delicate,choi2024ltm}. With the advent of Gaussian splatting, a number of works have also proposed mesh extraction from Gaussians~\citep{huang20242d,guedon2025milo,yu2024gaussian,zhang2024rade,guedon2024sugar}. RaDe-GS and 2DGS propose geometric regularizations to improve the depth and normal consistency of Gaussian splats~\citep{huang20242d,zhang2024rade}. GOF defines an opacity field based on the Gaussians and uses Marching Tetrahedra to extract the isosurface of the opacity field. \citet{held2025meshsplatting} apply restricted Delaunay triangulation to a set of triangle splats. Our work builds on MILo~\citep{guedon2025milo}, which uses Gaussian splats to provide a set of pivot points on which an occupancy function can be defined. They use this to learn its extracted isosurface throughout a joint optimization with the Gaussians. We extend their method by learning the mesh's texture and also leverage recent textured primitives to reduce the mesh's size.

\subsection{Hybrid Representations}

\begin{figure*}
    \begin{overpic}[width=1.0\linewidth]{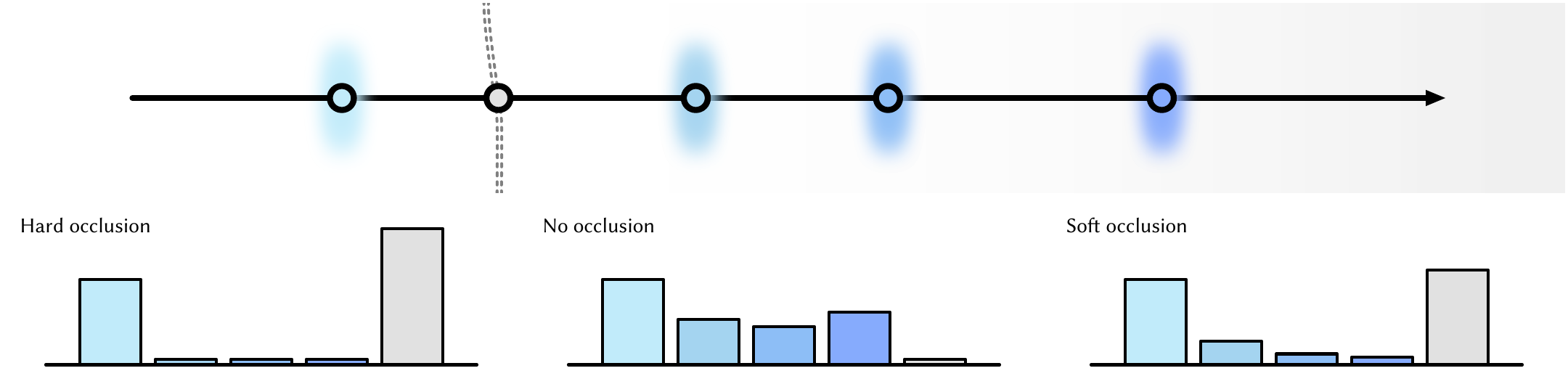}
    \put(70,2){\makebox[0pt]{\scriptsize$\alpha_0 T_0$}}
    \put(118.2,2){\makebox[0pt]{\scriptsize$\alpha_1 T_1$}}
    \put(166.3,2){\makebox[0pt]{\scriptsize$\alpha_2 T_2$}}
    \put(214.5,2){\makebox[0pt]{\scriptsize$\alpha_3 T_3$}}
    \put(262.6,2){\makebox[0pt]{\scriptsize$1{-}\sum\cdot$}}

    \put(403.4,2){\makebox[0pt]{\scriptsize$\alpha_0 T_0$}}
    \put(451.5,2){\makebox[0pt]{\scriptsize$\alpha_1 T_1$}}
    \put(499.7,2){\makebox[0pt]{\scriptsize$\alpha_2 T_2$}}
    \put(547.8,2){\makebox[0pt]{\scriptsize$\alpha_3 T_3$}}
    \put(595.9,2){\makebox[0pt]{\scriptsize$1{-}\sum\cdot$}}

    \put(736.7,2){\makebox[0pt]{\scriptsize$\alpha_0 T_0$}}
    \put(784.8,2){\makebox[0pt]{\scriptsize$\alpha_1 T_1$}}
    \put(833,2){\makebox[0pt]{\scriptsize$\alpha_2 T_2$}}
    \put(881.1,2){\makebox[0pt]{\scriptsize$\alpha_3 T_3$}}
    \put(929.3,2){\makebox[0pt]{\scriptsize$1{-}\sum\cdot$}}
    
    \put(70,76.9){\makebox[0pt]{\scriptsize$\times 1$}}
    \put(118.2,26){\makebox[0pt]{\scriptsize$\times 0$}}
    \put(166.3,26){\makebox[0pt]{\scriptsize$\times 0$}}
    \put(214.5,26){\makebox[0pt]{\scriptsize$\times 0$}}

    \put(403.4,76.9){\makebox[0pt]{\scriptsize$\times 1$}}
    \put(451.5,51.5){\makebox[0pt]{\scriptsize$\times 1$}}
    \put(499.7,46.8){\makebox[0pt]{\scriptsize$\times 1$}}
    \put(547.8,56.1){\makebox[0pt]{\scriptsize$\times 1$}}

    \put(736.7,76.9){\makebox[0pt]{\scriptsize$\times 1$}}
    \put(784.8,37.6){\makebox[0pt]{\scalebox{0.75}{\tiny$\times e^{-\rho \Delta t_1}$}}}
    \put(833,29.5){\makebox[0pt]{\scalebox{0.75}{\tiny$\times e^{-\rho \Delta t_2}$}}}
    \put(881.1,27.4){\makebox[0pt]{\scalebox{0.75}{\tiny$\times e^{-\rho \Delta t_3}$}}}
    \end{overpic}
  \caption{\textbf{Hybrid rendering.} Our hybrid rendering algorithm (right) adjusts the blending weights of each Gaussian according to their depth. Note that Gaussians in front of the mesh are not re-weighted. This is in contrast to strategies such as discarding all Gaussians behind the mesh (left) or accepting all Gaussians without modification (center).}
  \label{fig:rendering}
\end{figure*}

Combining the strengths of different representations has been a motivation for several prior works. MobileNeRF optimizes a set of deformable planes which are textured with neural features~\citep{chen2023mobilenerf}. VMesh learns a hybrid mesh and NeRF representation to alleviate the computationally expensive neural field computations~\citep{guo2023vmesh}. \citet{wang2023adaptive} combine a neural field with an explicit mesh to form a shell in order to accelerate rendering. HybridNeRF models the extent to which a region is a surface in order to reduce the number of NeRF queries~\citep{turki2024hybridnerf}. Several works in human reconstruction have also considered incorporating Gaussians into existing human models~\citep{qian2024gaussianavatars,svitov2024haha,shao2024splattingavatar}. For general scenes, SuGaR samples points from Gaussian splats and uses Poisson Surface Reconstruction to extract a mesh, which Gaussians can be bound to~\citep{guedon2024sugar,kazhdan2006poisson}. Gaussian Frosting~\citep{guedon2024gaussian} extends this structure to form a shell around the mesh which can be used to animate and control a 3DGS model with fuzzy regions. Following a similar motivation, MeshGS learns to bind a portion of a 3DGS model to a mesh~\citep{choi2024meshgs}. Gaussian-enhanced surfels uses a set of opaque surfels to provide occlusion so that Gaussians can be blended in an order-invariant manner~\citep{ye2025gaussian,ye2026depth}. Closest to our work is that of \citet{huang2025hybrid}, which proposes using a textured mesh along with Gaussians for faster rendering. Their work only handles relatively simple indoor scenes while we provide a general solution that can handle scenes with complex geometry.

\section{Rendering}

\subsection{Preliminaries}

Our hybrid representation is composed of a Gaussian splatting representation alongside a mesh representation. The mesh provides two functions: It defines an occlusion depth, which culls unnecessary splats. Additionally, the mesh can model textured appearance in the scene, particularly in opaque regions.

To render Gaussian splats cohesively with a mesh, we revisit the 3DGS rendering equation. For a given pixel which observes $k$ splats with colors $\colour_{0}, \ldots, \colour_{k-1}$, their $\alpha$-values $\alpha_0, \ldots, \alpha_{k-1}$ at that pixel are computed from the geometric attributes. These are alpha-composited along with a background color $\colour_{bg}$ to yield the final output,
\begin{equation}\label{eq:3dgs}
    \colour_{\text{splat}} = \colour_{\text{bg}} + \sum_{i=0}^{k-1} (\colour_i - \colour_{\text{bg}}) \alpha_i T_i,\quad T_i = \prod_{j=0}^{i-1} (1-\alpha_j).
\end{equation}

The 3DGS rendering splats each 3D Gaussian into an approximate 2D Gaussian in the image plane and sorts based on their mean's depth. Equivalently, each 3D Gaussian is approximated by a flattened 2D Gaussian which shares its mean and is parallel to the image plane, then alpha-composited as if it were a set of multi-plane images. A mesh can be rendered consistently with a set of multi-plane images by culling the portions of the images which lie behind the mesh. However, we find that this leads to artifacts and poor optimization in the case of Gaussian splats as occlusion becomes a discontinuous selection.

\subsection{Soft Occlusion}

We propose a simple soft occlusion strategy that supports a continuous interaction between Gaussians and a mesh. For a pixel, let $\depth_{\text{mesh}}$ and $\colour_{\text{mesh}}$ be its rasterized mesh depth and color, respectively. Let $\depth_{i}$ be the depth of Gaussian $i$ within this pixel. Each vertex of the mesh is assigned an occlusion strength, which is rasterized to give per-pixel values. Let $\rho \in (0, \infty)$ be the occlusion strength for this pixel. We define the hybrid render as
\begin{equation}\label{eq:hybrid}
    \colour_{\text{hybrid}} = \colour_{\text{mesh}} + \sum_{i=0}^{k-1} (\colour_i - \colour_{\text{mesh}}) \alpha_i T_i \exp\left(-\rho\relu(\depth_i - \depth_{\text{mesh}}) \right).
\end{equation}

Essentially, $\colour_{\text{mesh}}$ replaces the background color present in \Cref{eq:3dgs}. However, there is an additional factor, $\exp(-\rho \relu(\depth_i - \depth_{\text{mesh}}))$, governed by the relative depths of the mesh and Gaussians. When $\rho \to 0$, the hybrid rendering allows the Gaussians to contribute more to the render. When $\rho \to \infty$, the Gaussians beyond the mesh depth are cut off.

This rendering enables a soft occlusion of Gaussians. A Gaussian which partially intersects the mesh will smoothly disappear from the render rather than creating a sharp discontinuity in the image. Additionally, the final color, $\colour_{\text{hybrid}}$, is continuous with respect to the depth of each Gaussian. This equation also leads to a well-principled occlusion culling scheme. For $\depth_i > \depth_{\text{mesh}} - \rho^{-1}\ln \epsilon,$ we have $\frac{\partial \colour_{\text{hybrid}}}{\partial \colour_i} < \epsilon.$ For $\epsilon$ small, we can cull these Gaussians with negligible impact on the render. In practice, we choose $\epsilon = \frac{1}{255}$, following the alpha threshold of 3DGS~\citep{kerbl20233d}.

\begin{figure*}
  \includegraphics[width=\linewidth]{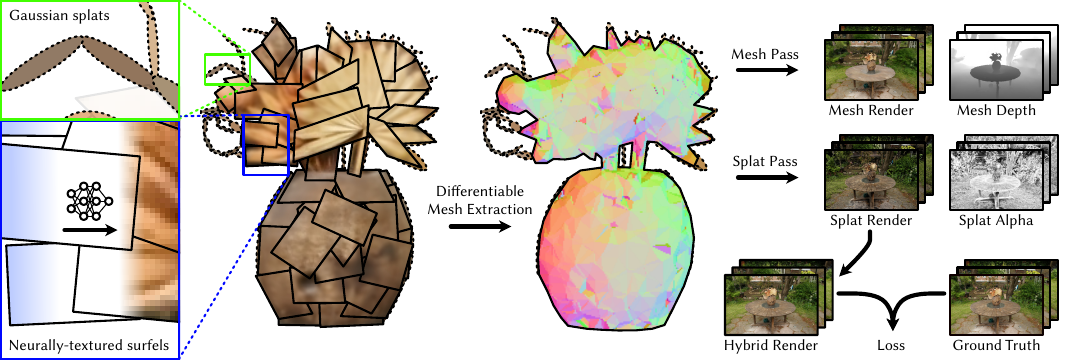}
  \caption{\textbf{Joint optimization.} We represent our model using Gaussian splats and neurally-textured surfels during training. The surfels are used to implicitly define the learnt mesh, which is supervised through the hybrid render.}
  \label{fig:method}
\end{figure*}

\subsection{Efficient Rasterization}
To show feasibility of our representation for high-performance rendering for consumer hardware, we develop an optimized GPU hardware rasterizer for rendering splats and meshes. This is applied both for our hybrid approach and all other methods we compare against. %

\subsubsection{Hardware Rasterization for Splats}

We render all Gaussian splats using \emph{GPU hardware rasterization} by rasterizing camera-facing quads composed of two triangles rather than the CUDA-based splat rasterizer~\citep{kerbl20233d}.
Correct alpha blending with hardware rasterization requires drawing splats in depth order,
so we sort splats by depth each frame.
In contrast to per-tile sorting in the CUDA rasterizer~\citep{kerbl20233d},
we use a \emph{single global radix sort} keyed by depth.

\subsubsection{Hybrid mesh+splat rendering}
For our hybrid approach and when evaluating SuGaR meshes~\citep{guedon2024sugar}, we need to render an opaque mesh.
We use a three-stage pipeline:
(1) an opaque forward pass for the mesh (diffuse-only),
(2) depth linearization, and
(3) splats with hardware rasterization.
This enables
\emph{hard} occlusion via the GPU depth test and the
\emph{soft} occlusion via depth-aware attenuation described above.

Beyond adopting hardware rasterization,
we introduce a set of rendering optimizations that materially shift performance.

\emph{Aggressive culling.} Beyond frustum culling, we drop very low-opacity splats (\(<0.01\)) and extremely large splats (\(>20\%\) of the viewport).

\emph{Sequential SH memory access.} Splat color is computed from spherical harmonic (SH) coefficients.
If SH evaluation is done after sorting, each thread accesses SH coefficients at scattered indices \(s_i\) (sorted order), leading to poor cache/coalescing.
We instead fuse SH evaluation into the culling stage where thread rank \(i\) accesses SH coefficients sequentially, and then carry the evaluated color through sorting/projection.
This transforms random post-sort reads into sequential reads.%

\emph{Minor optimizations.} We quantize depth to 16-bit keys, cutting radix-sort passes while preserving stable visuals in our setting, and pack projected parameters into \texttt{half2} and use indirect dispatch sized by the visible splat count.

We optimize mesh rendering with techniques chosen for hardware constraints (bandwidth, ALU balance, and draw efficiency when there are many triangles). The models we evaluate have 700K-1.5M triangles. We take advantage of the fact that they are albedo-only, come from reconstruction with predictable UV layouts, and they have fewer texels per triangle.

\emph{Compressed textures.} We use ASTC \(6\times 6\) compression~\citep{nystad2012astc} to reduce texture bandwidth with minimal quality loss.%

\emph{Procedural UV reconstruction.} We remove per-vertex UV attributes and reconstruct grid UVs in the vertex shader, trading ALU for bandwidth.%

\emph{GPU-driven meshlet rendering.}
We implement a GPU-driven meshlet pipeline:
(1) preprocess triangles into meshlets (64 triangles per meshlet) and Morton-sort to improve locality~\citep{morton1966morton};
(2) compute per-meshlet AABBs; and
(3) per frame, run a compute shader that frustum-culls meshlets and compacts visible indices into an index buffer using a workgroup prefix-sum + atomic allocation strategy (scan-style compaction)~\citep{blelloch1990prefix}.
Finally, we issue an indirect draw using the compacted index count.
Meshlet rendering is an established approach for dealing with scenes of high geometry complexity, leading up to GPU HW designed for them~\citep{kubisch2018meshshaders}.
Our technique here is also similar in spirit to visibility buffers~\citep{burns2013visibility}. Though we have only considered frustum visibility and not GPU-driven occlusion culling, we see that the meshlet approach still yields concrete speedups.

\section{Hybrid Optimization}

\label{sec:optimization}

\subsection{Preliminaries}

To learn the mesh's geometry without needing to perform local connectivity operations, we build on mesh-in-the-loop optimization and represent the mesh vertices and faces as the output of a differentiable mesh extraction step~\citep{guedon2025milo}. In MILo, a set of proxy primitives is trained via photometric supervision. Of these, $K$ are sampled and nine pivot points in $\mathbb{R}^3$ are defined for each one, forming a box around the primitive plus its center. Specifically, for a primitive with scales $\sigma_{i,1}, \sigma_{i,2}, \sigma_{i,3}$ and rotation matrix $R_i=\begin{pmatrix} a_{i,1} & a_{i,2} & a_{i,3}\end{pmatrix} \in \mathbb{R}^{3\times3}$ we select the pivot points
\begin{equation*}
\{\mu_i, \mu_i \pm 3\sigma_{i,1} a_{i,1} \pm 3\sigma_{i,2} a_{i,2} \pm \sigma_{i,3} a_{i,3}\}.
\end{equation*}

Together, these $9K$ pivot points define a Delaunay tetrahedralization which partitions space. Furthermore, each of the pivot points is given a learnable value represented as $f \in \mathbb{R}^{9K}$. These values define a continuous occupancy field, from which a mesh is extracted using differentiable Marching Tetrahedra~\citep{shen2021deep}.

Empirically, the number of faces produced is proportional to the number of proxy primitives, $K$, and it can be proved that it is bounded by $54K$. MILo uses an importance score to reduce the number of splats from millions to 500\,000. However, even this process produces meshes with tens of millions of faces which is too cumbersome for real-time rendering. Instead, our hybrid optimization scheme produces a textured mesh with under a million faces.

\subsection{Lightweight Mesh Optimization} 

To cap the number of faces to a million, we need 20\,000 or fewer proxy primitives. In order to learn such a sparse set of primitives, we follow recent work which learns the low-frequency geometry with a sparse set of primitives while modelling high-frequency appearance with a neural field~\citep{rong2025nexels}. The geometry is a set of surfels modelled by Gaussian distributions each parameterized by a mean, scale, rotation, gamma, and opacity. Each surfel has a texture implicitly defined on itself by a neural field.

We adapt the neural field, $\field: \mathbb{R}^3 \to \mathbb{R}^4$, so that it fulfills three joint roles: 1) It models the texture on the proxy surfels so that the surfels can model the geometry itself following~\citet{rong2025nexels}; 2) It also models the texture on mesh itself; and 3) It models the occlusion strength in 3D space. These three roles can be fulfilled by a single field because of how related they are.

The first two roles can clearly be shared: the optimal field should represent the view-independent color at any point $x$ as $\field(x)[:3]$. This can be computed at either the mesh's surface or on the surfels, assuming we have a depth map $\depth$. At the pixel corresponding to a camera ray with world-space origin $\mathbf{o}$, we assign the pixel's mesh color as $\field(\mathbf{o} + \depth \mathbf{d})$. Since the final baked texture is diffuse, we only model diffuse colors with $\field$. We do not anti-alias the neural field.

It's less obvious why the occlusion strength should be modelled by $\field$ rather than as learnable vertex attributes. The mesh vertices change whenever Marching Tetrahedra is applied, so the occlusion strength cannot be directly parameterized per-vertex. Also, the occlusion strength corresponds to the occupancy of the scene. Mesh vertices which extrude from the true surface cannot be fixed by adding Gaussians. Instead, the field learns the occupancy of the scene in order to reduce the functional opacity of incorrect geometry. The per-vertex occlusion strength can then be computed as $\field(v)[3]$ where $v$ is the vector of mesh vertices.

\subsection{Joint Training}

\begin{table*}[t]
    \centering
    \resizebox{\textwidth}{!}{\begin{tabular}{lcccccccccccc}
\toprule & \multicolumn{4}{c}{Mip-NeRF360} & \multicolumn{4}{c}{Tanks \& Temples} & \multicolumn{4}{c}{DeepBlending}\\
Method & PSNR & SSIM & LPIPS & \# G & PSNR & SSIM & LPIPS & \# G & PSNR & SSIM & LPIPS & \# G \\
\cmidrule(l{3pt}r{3pt}){1-1}\cmidrule(l{3pt}r{3pt}){2-5}\cmidrule(l{3pt}r{3pt}){6-9}\cmidrule(l{3pt}r{3pt}){10-13}
3DGS & 27.50 & 0.816 & 0.215 & 2731K & 23.83 & 0.854 & 0.169 & 1572K & 29.78 & 0.907 & 0.239 & 2479K \\
3DGS-MCMC & 28.00 & 0.836 & 0.188 & 3183K & 24.62 & 0.871 & 0.146 & 1850K & 29.55 & 0.907 & 0.236 & 2950K \\
MiniSplatting2 (18K+10K) & 27.48 & 0.822 & 0.212 & 616K & 23.62 & 0.847 & 0.178 & 352K & 29.96 & 0.910 & 0.240 & 644K \\
\cmidrule(l{3pt}r{3pt}){1-1}\cmidrule(l{3pt}r{3pt}){2-5}\cmidrule(l{3pt}r{3pt}){6-9}\cmidrule(l{3pt}r{3pt}){10-13}
SuGaR & 25.70 & 0.752 & 0.279 & 1445K & 21.60 & 0.794 & 0.225 & 1369K & 29.05 & 0.884 & 0.283 & 953K \\
Gaussian Frosting & 26.76 & 0.801 & 0.214 & 5340K & 23.18 & 0.842 & 0.167 & 5198K & 29.58 & 0.904 & 0.234 & 5001K \\
Ours & 27.17 & 0.818 & 0.215 & 616K & 23.14 & 0.837 & 0.182 & 352K & 29.79 & 0.908 & 0.239 & 644K \\
\bottomrule
    \end{tabular}}
    \caption{\textbf{Unconstrained setting.} We evaluate Gaussian splatting and hybrid representations with an unconstrained number of parameters.}
    \label{tab:full}
\end{table*}

We perform joint training of our mesh and Gaussians representations over 10,000 iterations corresponding to sampled training set views. We initialize our Gaussians from a 3DGS model trained using the MiniSplatting2 routine for 18,000 iterations~\citep{fang2024mini2}. The initial 3DGS model has already undergone densification while our training pipeline will only remove primitives from this dense initialization.

The hybrid render is computed following \Cref{eq:hybrid}.
For the first 5,000 iterations, we optimize the surfels without performing the mesh extraction steps. This allows them to optimize towards the correct surface first. Over this duration where no mesh is available, we still produce a mesh depth image, mesh render, and hybrid render. We do so by supplying the mean surfel depth as the mesh depth, which is then used with $\field$ to produce the mesh render. Furthermore, the occlusion strength, $\rho$, is constant during this period and follows an exponential schedule from $\rho_i$ to $\rho_f$. Initially, it's set to a low value, $\rho_i = 10^{-3}$ so that the Gaussians can be freely rendered without being occluded. It then follows an exponential schedule to gradually become more opaque, ending at $\rho_f = 10$. Empirically, we observe that the surfel depths are able to learn from this gradient signal more effectively than the extracted mesh depths.

In the latter 5,000 iterations, the Delaunay tetrahedralization and mesh extraction steps are regularly performed, and the mesh is optimized. The per-vertex $\rho$ is also optimized via $\field$. To ensure continuity between the end of $\rho$'s exponential schedule and its beginning as the output of $\field$, we use the output activation function $\rho_f\exp(\cdot)$ to compute $\rho$. We initialize the relevant weights of $\field$ to $0$ so that the occlusion strength at each vertex position is guaranteed to start at $\rho_f$ when the mesh optimization begins.

\paragraph{Losses} We inherit the regularizations used for mesh-in-the-loop optimization and nexels, which we denote as $\mathcal{L}_{\text{milo}}$ and $\mathcal{L}_{\text{nexels}}$. In addition to these losses, we include the photometric loss between the hybrid render and the ground truth,
\begin{equation}
    \mathcal{L}_{\text{hybrid}} = (1 - \lambda_{\text{D-SSIM}})\mathcal{L}_{1}(\mathbf{I}_{\text{hybrid}}, \mathbf{I}_{\text{GT}}) + \lambda_{\text{D-SSIM}} \mathcal{L}_{\text{D-SSIM}}(\mathbf{I}_{\text{hybrid}}, \mathbf{I}_{\text{GT}}).
\end{equation}

Furthermore, we include a simple photometric loss on the mesh render,
\begin{equation}
    \mathcal{L}_{\text{mesh}} = \mathcal{L}_{1}(\mathbf{I}_{\text{mesh}}, \mathbf{I}_{\text{GT}}).
\end{equation}

We include a penalization on the weight corresponding to the Gaussian render. Denoting the alpha render as $\mathbf{A}$, we define the alpha loss as its mean,
\begin{equation}
    \mathcal{L}_{\text{alpha}} = \frac{\lambda_{\text{alpha}}}{HW} \sum_{x=0}^{W-1} \sum_{y=0}^{H-1} \mathbf{A}_{xy}.
\end{equation}
This loss discourages the Gaussians from being applied where they are not needed, e.g. where the mesh already is sufficient.

Finally, we include a penalization on the renders of the occlusion strengths, $\rho$. This is defined as
\begin{equation}
    \mathcal{L}_{\rho} = \frac{\lambda_{\rho}}{HW} \sum_{x=0}^{W-1} \sum_{y=0}^{H-1} \rho_{xy}^{-1}.
\end{equation}
This prevents the mesh from losing its occlusion strength.

After the training is finished, we use the optimized surfels and pivots to extract the mesh. The neural field is baked into a UV-mapped texture. We only store RGB irradiance into our textures. We employ a per-face texturing where every two triangles are mapped to $P\times P$ pixels in the texture map. We discard the surfels and neural field and return only the textured mesh and Gaussians for inference and downstream use.

\section{Results}

\subsection{Implementation}

We implement our training pipeline in Python using PyTorch and its autograd features, with custom CUDA kernels to support our hybrid rendering. We use the nvdiffrast library for differentiable mesh rendering and the tinycudann library to apply the neural field~\citep{laine2020modular,muller2022instant}. We use $20,000$ surfels for all experiments so that our meshes have under a million faces. We use $\lambda_{\text{alpha}} = 0.01$ and $\lambda_{\rho} = 0.001$ for all experiments. When baking the neural field into a texture, we use $P=8$. All models are trained on a NVIDIA A100 GPU. For inference and evaluation on consumer hardware, we modify the Vulkan rasterizer used by \citet{milef2025learning}. We incorporate our hybrid rendering scheme into the rasterizer as a two-pass render.

\subsection{Baselines and Metrics}
Experiments are run on all nine scenes of the Mip-NeRF360 dataset~\citep{barron2022mip}. Following prior work, we hold out every eighth image as the test set and use the remaining images as the training set. For our baselines, we consider models which are able to run efficiently on consumer hardware. Hence, we specifically compare against splatting methods which allow for tuning to a low number of splats, particularly GaussianSpa~\citep{zhang2025gaussianspa}, 3DGS-MCMC~\citep{kheradmand20243d}, and MiniSplatting2~\citep{fang2024mini2}.

We evaluate the visual quality of each model using PSNR, SSIM, and LPIPS. We rendered these images in our training framework. For timings, we evaluate using a Windows desktop with a NVIDIA RTX 5090 GPU. We measure timings by rendering the model from all test views, with 30 frames for warm-up followed by 60 frames of measurement per view. We render at twice the resolution of the training images.

\begin{table}[t]
    \centering
    \small
    \begin{tabular}{lcccccc}
        \toprule & PSNR & SSIM & LPIPS  & \# V & \# F \\
        \midrule
        MILo & 22.23 & 0.671 & 0.347 & 6153K & 12307K \\
        Nerf2Mesh & 21.45 & 0.552 & 0.346 & 359K & 710K \\
        SuGaR (only mesh) & 20.00 & 0.583 & 0.431 & 4335K & 1445K \\
        Ours (only mesh) & 20.56 & 0.552 & 0.450 & 360K & 736K \\
        \bottomrule
    \end{tabular}
    \caption{\textbf{Mesh comparisons.} We evaluate different methods for extracting meshes with an unconstrained number of parameters.}
    \label{tab:mesh}
\end{table}

\subsection{Quality-Speed Trade-Off}

\begin{figure*}[tp]
    \centering
  \includegraphics[width=\linewidth]{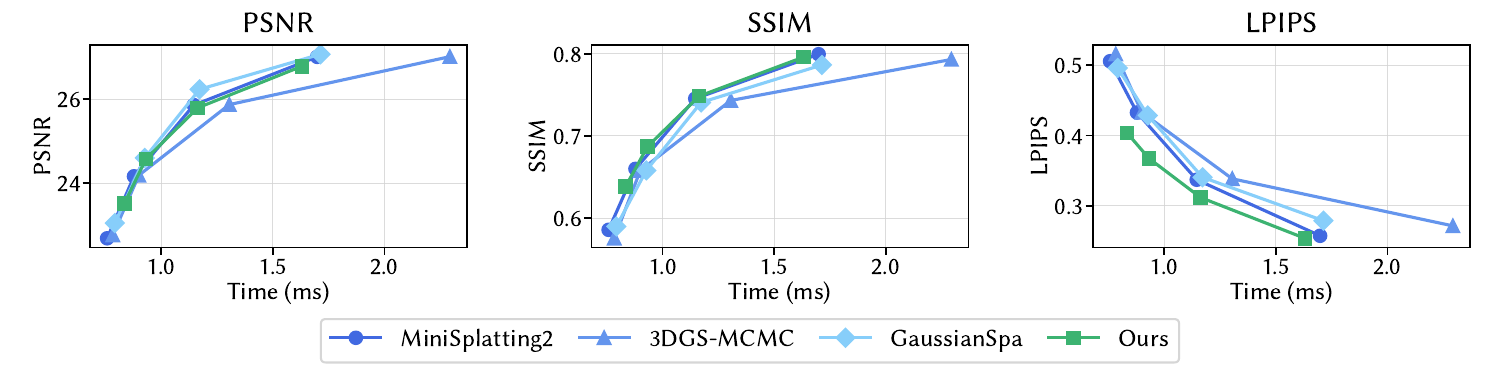}
  \caption{\textbf{Quality-speed trade-off.} We show the quality-speed trade-off of our hybrid representation compared to other Gaussian splatting representations as the number of Gaussians varies.}
  \label{fig:timing}
\end{figure*}

For each baseline and each scene of the Mip-NeRF360 dataset, we train four different models with the limit on the number of Gaussians set to 10K, 30K, 100K, and 300K, respectively. In \Cref{fig:timing}, we plot the photometric quality of each model against the rendering speed on a NVIDIA RTX 5090 GPU. The hybrid models present a better trade-off between perceptual quality (LPIPS) and rendering time than any of the Gaussian splatting models. Despite the fact that we have additional overhead from rendering the mesh, we are able to match the timings of the baselines thanks to the improvements in overdraw. For example, our hybrid representations limited to 100K Gaussians render at 1.2 ms and have an average LPIPS of 0.312 while 3DGS-MCMC at 100K takes 1.3 ms to render and has a worse LPIPS at 0.338. Our model is also the best for SSIM up to 100K Gaussians, although by very small margins at higher counts. For PSNR, the hybrid model is generally very close to being the best.

We include qualitative comparisons of the 10K Gaussian models against the Mip-NeRF360 scenes in \Cref{fig:qualitative}. For two of the scenes, \textsc{counter} and \textsc{kitchen}, our hybrid model has faster rendering rates and has better PSNR, SSIM, and LPIPS than the three baselines.

\input{figures/qualitative}

\subsection{Unconstrained Setting}
We additionally show our hybrid representation on novel view synthesis when run at an unconstrained number of parameters. We compare against splat-based models~\citep{kerbl20233d,kheradmand20243d,fang2024mini2} and hybrid splat-mesh methods~\citep{guedon2024sugar,guedon2024gaussian}. As we initialize from MiniSplatting2 at 18K iterations and optimize for an additional 10K iterations, we report its metrics following 28K iterations in a similar fashion.

As shown in~\Cref{tab:full}, we find that our hybrid model maintains similar quality as its initial splat representation. Among the hybrid methods, ours clearly outperforms SuGaR. Gaussian Frosting and ours are relatively even in photometric quality, but Gaussian Frosting uses over five million splats per scene.

\input{figures/comparison}
\input{figures/limitations}

We further evaluate mesh-based models in \Cref{tab:mesh} on the Mip-NeRF360 scenes without a limit on the mesh size. We observe that meshes trail behind in general due to their inability to handle general materials. For MILo, we render the mesh using vertex colors~\citep{guedon2025milo}.

\subsection{Ablations}

In \Cref{tab:ablation}, we ablate on design choices made. These are evaluated with 10K Gaussians on the Mip-NeRF360 scenes. We first verify that including the mesh boosts photometric quality. Indeed, without the mesh, PSNR drops by 0.83 dB. We also check whether the per-vertex occlusion strength is necessary. We find that using a constant $\rho$ instead leads to slightly worse performance. Qualitatively, we find that using a constant $\rho$ results in poor geometry around edges, as shown in \Cref{fig:ablations}. Finally, we check whether $\mathcal{L}_\rho$ is necessary. We find that it degrades photometric quality slightly, but it ensures that the occlusion strength is only weakened in necessary areas, as shown in \Cref{fig:ablations}.

\begin{table}[t]
    \centering
    \begin{tabular}{lccc}
        \toprule
        Model & PSNR & SSIM & LPIPS \\
        \midrule
        No mesh & 22.68 & 0.586 & 0.506\\
        Constant $\rho$ & 23.28 & 0.633 & 0.411 \\
        No $\mathcal{L}_{\rho}$ & 23.59 & 0.641 & 0.399\\
        \midrule
        Full model & 23.51 & 0.639 & 0.403 \\
        \bottomrule
    \end{tabular}
    \caption{\textbf{Ablations.} We show the results of various ablations.}
    \label{tab:ablation}
\end{table}

\input{figures/ablations}

\subsection{Discussion}

\paragraph{Limitations}
The quality of our hybrid representation is highly dependent on the optimized mesh. As our mesh is much more constrained than prior work for efficiency reasons, we find that this can lead to artifacts as shown in \Cref{fig:limitations}, such as jagged edges and limited texture details. Additionally, the learned texture only encodes irradiance, as is common in other works that extract meshes from neural radiance fields~\citep{guedon2025milo, held2025triangle, guedon2024sugar}. Finally, timing results depend on the hardware setup. The techniques we employed for our hybrid rasterization are generally well-supported, but the efficiency gains may vary.

\section{Conclusion}

We present a novel hybrid representation that combines opaque meshes with Gaussian splats for efficient rendering and high reconstruction quality. Our results demonstrate that incorporating meshes into splatting-based representations yields improved perceptual quality at similar rendering speeds. We envision future work in material modelling of the mesh to further boost visual results. Extending our results to large-scale scenes and developing level-of-detail systems for hybrid representations is another exciting direction.

\bibliographystyle{assets/plainnat}
\bibliography{main}

\clearpage
\beginappendix

\section{Additional Details}

\subsection{Losses}

Following MILo~\citep{guedon2025milo}, we regularize the mesh using the accompanying primitives -- in this case, the textured surfels. The primary loss they use encourages the geometry of the mesh to match that of the surfels and vice-versa:

\begin{alignat*}{3}
    \mathcal{L}_{\text{MD}} &=&& && \sum_{\text{pix}} \log\left(1 + |\mathbf{D}_{\text{mesh,pix}} - \mathbf{D}_{\text{surfel,pix}}|\right),\\
    \text{ and }\mathcal{L}_{\text{MN}} &=&& && \sum_{\text{pix}} (1 - \mathbf{N}_{\text{mesh, pix}} \cdot \mathbf{N}_{\text{surfel,pix}}),
\end{alignat*}

where $\mathbf{D}_{\cdot,pix}$ denotes the corresponding depth render and $\mathbf{N}_{\cdot,pix}$ denotes the corresponding normal render. Note that we use the normalized mean depth to compute the depth of the surfels, and use finite differences on the depth render to estimate the normal render. Additionally, we use the same additional regularizations. Specifically, we have

\begin{alignat*}{3}
    \mathcal{L}_{\text{erosion}} = \sum_{i} \max(0, f_{i,\text{center}}),
\end{alignat*}
where $f_{i, \text{center}}$ is the value of the pivot point at the center of surfel $i$. We also use their interior regularization,

\begin{alignat*}{3}
    \mathcal{L}_{\text{interior}} = \sum_{i} \sum_{j=0}^8 H\left(\sigma(-f_{i,j}), o_{i,j}\right) \cdot o_{i,j},
\end{alignat*}
where $H$ is binary cross-entropy, $\sigma$ is the sigmoid function, $f_{i,j}$ is the $j$th pivot of surfel $i$, and $o_{i,j}$ is its corresponding occupancy label which is updated every 200 iterations.

Put together, our MILo loss is
\begin{equation*}
    \mathcal{L}_{\text{MILo}} = \lambda_{\text{MD}} \mathcal{L}_{\text{MD}} + \lambda_{\text{MN}} \mathcal{L}_{\text{MN}} +
    \lambda_{\text{erosion}} \mathcal{L}_{\text{erosion}} +
    \lambda_{\text{interior}} \mathcal{L}_{\text{interior}}.
\end{equation*}

We use $\lambda_{\text{MD}} = 0.05, \lambda_{\text{MN}} = 0.05, \lambda_{\text{erosion}} = 0.005,$ and $\lambda_{\text{interior}} = 0.001$.

For the nexel losses, we use the same loss terms~\citep{rong2025nexels} with the exception of the grid weight loss. As we do not use the filtering step for anti-aliasing, we omit this regularization term.

\subsection{Method Details}

To optimize to 20,000 surfels, we follow the procedure proposed by Rong et al.~\citep{rong2025nexels} and initialize with half this amount. We use the same learning rates and also use a texture limit of 2. For the neural field, we use a hash table with $16$ levels and $2^{21}$ entries per level. The MLP which follows in the Instant-NGP architecture~\citep{muller2022instant} has two hidden layers, each with 64 neurons. Since surfels are 2D primitives and their last scale term is technically $0$, we instead use a constant $\sigma_3=0.1$ to define the pivot points around each surfel.

\section{Additional Results}

\Cref{tab:desktop_timings} shows the entries of \Cref{fig:timing} of the main paper.

\begin{table}[h!]
    \centering
    \footnotesize
    \begin{tabular}{lcccccc}
\toprule
Method & Cap & \# G & PSNR & SSIM & LPIPS & Time (ms) \\
\cmidrule(l{3pt}r{3pt}){1-1}\cmidrule(l{3pt}r{3pt}){2-7}
MiniSplatting2 & 10K & 8K & 22.68 & 0.586 & 0.505 & 0.76 \\
MiniSplatting2 & 30K & 25K & 24.16 & 0.660 & 0.433 & 0.88 \\
MiniSplatting2 & 100K & 85K & 25.85 & 0.745 & 0.337 & 1.15 \\
MiniSplatting2 & 300K & 250K & 27.00 & 0.800 & 0.258 & 1.70 \\
\cmidrule(l{3pt}r{3pt}){1-1}\cmidrule(l{3pt}r{3pt}){2-7}
3DGS-MCMC & 10K & 10K & 22.76 & 0.575 & 0.515 & 0.78 \\
3DGS-MCMC & 30K & 30K & 24.18 & 0.658 & 0.433 & 0.90 \\
3DGS-MCMC & 100K & 100K & 25.87 & 0.743 & 0.338 & 1.31 \\
3DGS-MCMC & 300K & 300K & 27.01 & 0.793 & 0.272 & 2.29 \\
\cmidrule(l{3pt}r{3pt}){1-1}\cmidrule(l{3pt}r{3pt}){2-7}
GaussianSpa & 10K & 10K & 23.05 & 0.590 & 0.496 & 0.79 \\
GaussianSpa & 30K & 30K & 24.60 & 0.658 & 0.428 & 0.93 \\
GaussianSpa & 100K & 100K & 26.23 & 0.741 & 0.341 & 1.17 \\
GaussianSpa & 300K & 300K & 27.07 & 0.786 & 0.279 & 1.71 \\
\cmidrule(l{3pt}r{3pt}){1-1}\cmidrule(l{3pt}r{3pt}){2-7}
Ours & 10K & 8K & 23.51 & 0.639 & 0.403 & 0.83 \\
Ours & 30K & 25K & 24.58 & 0.687 & 0.367 & 0.93 \\
Ours & 100K & 85K & 25.79 & 0.748 & 0.312 & 1.16 \\
Ours & 300K & 250K & 26.78 & 0.796 & 0.254 & 1.63 \\
\bottomrule
    \end{tabular}
    \caption{\textbf{Desktop timings.} We report Mip-NeRF360 quality and rasterization time while varying the cap on the number of Gaussians.}
    \label{tab:desktop_timings}
\end{table}

\end{document}